# Alternating-Bin Counting for Label-Free BER Estimation Under Unknown Interference

Boyu Chen and Zhibin Yu

***Abstract*—Adaptive receivers often need to evaluate model updates without access to the transmitted bits. Existing estimators may require knowledge of the interference distribution or overestimate the bit error rate under strong interference. We propose a label-free bit error rate estimator for quadrature phase-shift keying based on alternating-bin counting. By exploiting the fixed separation between the two possible observations for a given disturbance, the estimator is unbiased when the transmitted bits are equiprobable and the residual disturbance is independent of the target bit. For nonlinear receivers that alter this separation, we derive a shift recursion to estimate differences in bit error rates. On held-out recordings of four interference types, alternating-bin counting achieved a maximum absolute error of 0.19 percentage points. Of 28 receiver comparisons, 25 met the prespecified threshold of a 2% relative difference in bit error rate. Using received mixtures alone, the decision rule correctly identified the better receiver in all 25.**

***Index Terms*—Bit error rate, interference suppression, label-free estimation, model validation, self-supervised learning.**

## I. INTRODUCTION

RECEIVERS are updated, retuned, and compared across hardware versions, and each change calls for a BER check. When pilots are scarce or unknown interference is strong, estimators that need labeled bits or a known interference distribution no longer apply. Interference can vary widely across radio recordings [1]. Receivers that adapt through blind-spot prediction on unlabeled mixtures [2] need to detect harmful updates and fall back [3]. Adaptation can degrade performance [4], [5], and a separator can perform worse than no cancellation under unseen interference [6]. However, labeled signals are hard to collect in the field [7], and residual power can be a poor proxy for BER [8]. In our tests on one recorded interference type (CommSignal5G1, −15 dB SINR), enabling a canceller trained only on a different type increased estimated residual power by 38% but reduced BER from 30.03% to 28.84%. How, then, can receivers estimate BER without labels or an interference model (Fig. 1)?

To avoid relying on known bits and prior knowledge of the interference, researchers have developed several routes to label-free, or blind, BER estimation. Kernel density estimation is flexible but requires bandwidth selection [9], whereas Gaussian mixture fitting typically involves selecting the number of components and iteratively estimating their parameters [10], [11]. Predicting BER from amplitude histograms avoids specifying a disturbance distribution but requires labeled training data [12]. Converting blind EVM estimates [13] to BER assumes Gaussian noise. Confidence-based methods average error probabilities derived from soft outputs [14], [15], [16] or use labeled source-domain data for calibration [17], [18]. Averaging is inexpensive, but miscalibration can bias the estimate. Other methods need additional information: a pilot tone [19], observations from multiple links [20], or LDPC syndromes [21]. Counting methods are the simplest, but pseudoerror counts [22] must be extrapolated to the BER, and single-threshold counts [23], [24] overestimate it under strong interference. Recent methods [7], [25] compare receivers without labels but do not provide numerical BER estimates.

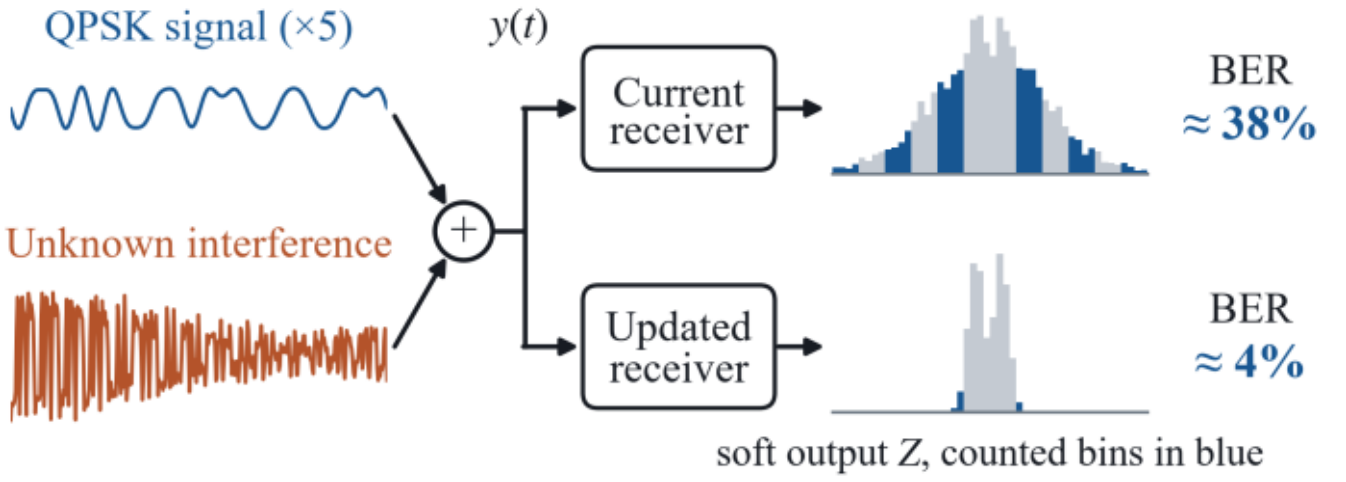

Fig. 1. The task: compare two receivers under unknown interference without the transmitted bits. The fraction of soft outputs in the blue bins estimates BER. Data: one CommSignal2 development frame at −21 dB SINR.

Two earlier ideas come closest to ours, and each leaves a gap. Single-threshold estimators [23], [24] count observations whose magnitudes exceed twice the signal amplitude. Under strong interference, however, both possible observations can exceed this threshold, although only one leads to a bit error. Kaiser [26] estimates the distribution of a variable observed with additive errors of known discrete distribution. Treating the transmitted signal as the error would yield the BER, but the interference must then be bounded below, and receivers that alter the signal spacing are not covered. In this letter, we exploit the fixed separation between the two possible observations for a given disturbance and count the observations in every other bin of that width. When the transmitted bits are equiprobable and the residual disturbance is independent of the current bit, the two observations are equally likely, which makes the count unbiased. The signal amplitude can also be estimated without labels [27], [28], and a related estimator covers fading [29].

We make three contributions. First, we derive an unbiased alternating-bin BER estimator that requires no model of the disturbance distribution. Under stronger assumptions, we bound the variance of the difference between the estimated and empirical BERs by $2p/n$, where $p$ is the BER and $n$ is the number of bits. Second, we derive a shift recursion that exploits the fixed input spacing to estimate the BER difference between two receivers even when nonlinear cancellation alters the output spacing. Third, we compare our approach with eight recent methods using synthetic QPSK signals mixed with four

This work has been submitted to the IEEE for possible publication. This work was supported by the Sichuan International Science and Technology Innovation Cooperation Project. *(Corresponding author: Zhibin Yu.)*

Zhibin Yu is with the School of Electrical Engineering, Southwest Jiaotong University, Chengdu, Sichuan 611756, China (e-mail: zbyu@swjtu.edu.cn).

Boyu Chen is with the SWJTU-Leeds Joint School, Southwest Jiaotong University, Chengdu 611756, China (e-mail: timecino@gmail.com).

types of recorded interference, three of which were unseen during source model training.

## II. Alternating-Bin Count

### *A. Signal Model*

We consider unit-energy quadrature phase-shift keying (QPSK). Each symbol is $(S_I + jS_Q)/\sqrt{2}$, where $S_I$ and $S_Q$ are independent, equiprobable signs. Both orthogonal components use the same decision rule. We model each real coordinate $Z$ before the hard decision as

$$Z = aS + W, \qquad S \in \{-1, +1\}, \qquad a = \frac{1}{\sqrt{2}}. \tag{1}$$

Here $S$ is the transmitted sign and $W$ includes residual interference and noise. The receiver knows the gain, phase, and bit mapping and decides $\hat{S} = \operatorname{sgn}(Z)$. We assume that $W$ is independent of the current sign $S$ and has no probability mass at odd multiples of $a$. It need not be symmetric or Gaussian.

A blind-spot receiver excludes the target symbol from the context that estimates its interference. If the disturbance and context are jointly independent of the target sign, subtracting a fixed function of the context preserves independence.

### *B. The Count and Why It Is Unbiased*

Starting at zero, we partition each half-axis into bins of width $2a$. We skip the first bin and count every other bin (Fig. 2(a)). The count indicator and its mean over $n$ bit coordinates are

$$g(Z) = \left\lfloor \frac{|Z|}{2a} \right\rfloor \bmod 2, \tag{2}$$

$$\hat{p} = \frac{1}{n} \sum_{i=1}^{n} g(Z_i). \tag{3}$$

For fixed $W = w$, the two observations $w + a$ and $w - a$ are equally likely. If $|w| < a$, both signs are detected correctly and neither observation is counted. If $|w| > a$, exactly one sign is detected incorrectly. Both observations then lie on the same side of zero, one bin width apart, so they occupy adjacent bins and exactly one is counted.

The counted observation can differ from the erroneous one. Given $W = w$, the probability that $Z$ is counted and the probability that the decision is wrong both equal one half for $|w| > a$ and zero for $|w| < a$. Averaging over $W$ gives the bit error rate (BER) $p$ of a uniformly selected bit,

$$\mathrm{E}[g(Z)] = \Pr(\hat{S} \neq S) = p. \tag{4}$$

The alternating shifts are related to the inversion formula for unequal mixture weights in [30, eq. (8)]. Here the spacing is known and the weights are equal.

### *C. Accuracy and Limits*

Let $E_i$ denote the error indicator for bit $i$ and $\bar{p}$ the empirical BER. Assume, more strongly, that the signs remain independent and equiprobable conditional on the full disturbance vector $\mathbf{W}$. If $m$ coordinates satisfy $|W_i| > a$, both $n\hat{p}$ and $n\bar{p}$ then have the same conditional binomial distribution with $m$ trials and success probability $1/2$.

To quantify their discrepancy on the same data, let $D_i = g(Z_i) - E_i$. The $D_i$ are conditionally independent with zero conditional means. Using ${D_i}^2 \leq g(Z_i) + E_i$ and (4), we obtain

$$\operatorname{Var}(\hat{p} - \bar{p}) = \frac{1}{n^2} \sum_{i=1}^{n} \mathrm{E}[{D_i}^2] \leq \frac{2p}{n}. \tag{5}$$

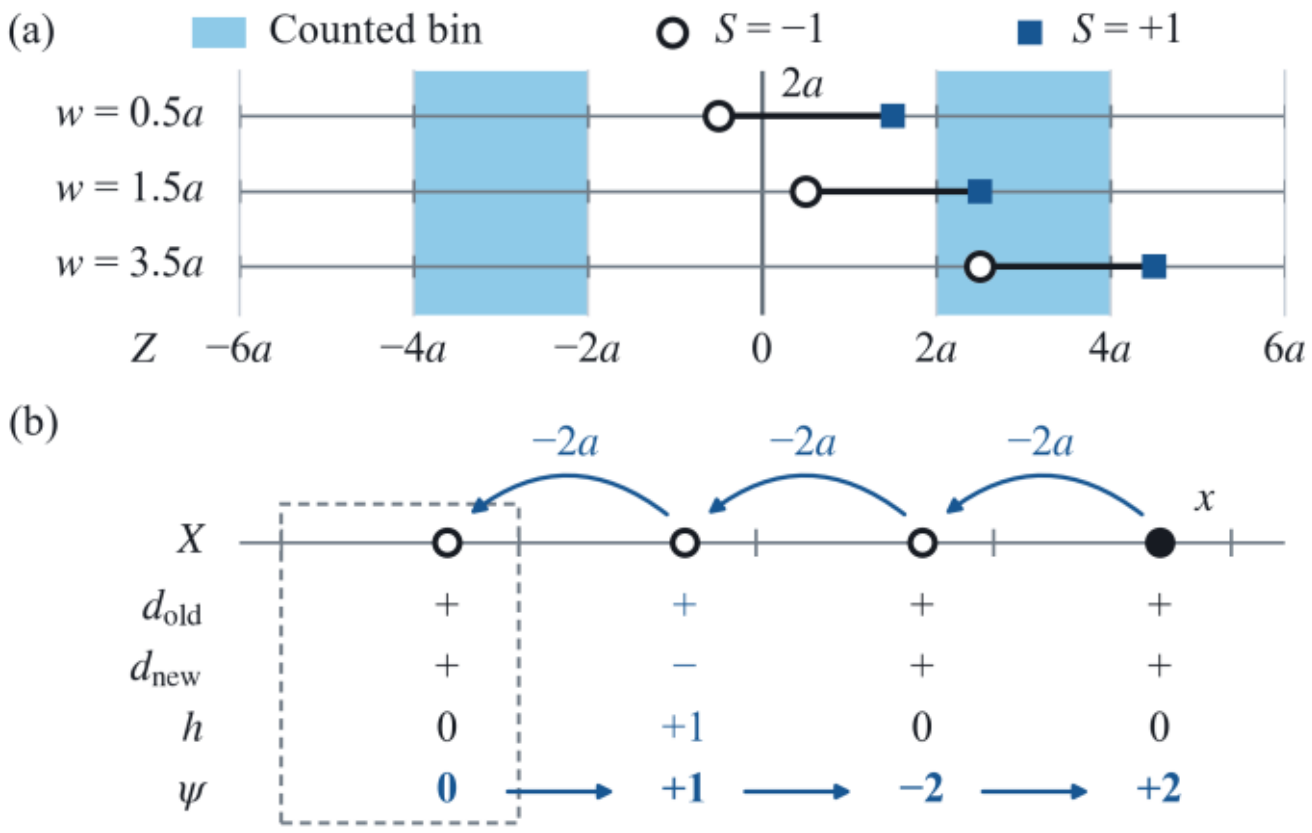

Fig. 2. (a) Blue bins contribute to the count. At $w = 1.5a$, the positive sign is counted and the negative sign is decoded incorrectly. At $w = 3.5a$, the erroneous sign is counted. (b) One example of shift recursion. The observed input $x$ (filled) moves by $2a$ at a time into $[-a, a)$. Both receivers decide at every point, and $\psi$ is built back outward with (8). After the last decision change, only the sign of $\psi$ alternates.

We use $\hat{p} \pm 3\sqrt{2\hat{p}/n}$ as approximate error bars. Dependence on other signs can invalidate (5) even when (4) holds.

The single-threshold rule [23], which counts $|Z| > 2a$, overestimates $p$ by $\Pr(|W| > 3a)/2$ because it counts both possible observations when $|w| > 3a$.

Both receivers must meet the conditions of (4) for a count-based comparison. Underestimating $a$ by 1% raised the 95th percentile of the estimated-to-empirical BER ratio to 1.087 on the development set. Unequal sign probabilities also break the argument. Training on evaluation frames, fitting a filter on the same frame, or using the current sample for cancellation can make the residual depend on the sign and reverse the estimated direction of a BER change.

## III. Accepting a Model Update

We compare a candidate and a reference receiver on the same held-out frames. A negative BER change $\Delta = p_{\mathrm{new}} - p_{\mathrm{old}}$ favors the candidate. Under the assumptions of Section II-A, we estimate this change by

$$\hat{\Delta} = \hat{p}_{\mathrm{new}} - \hat{p}_{\mathrm{old}}. \tag{6}$$

To preserve within-recording dependence, we draw 10,000 bootstrap samples of entire recordings with replacement, using the same recordings for both receivers. We average within recordings, then weight recordings equally.

We adopt the candidate if the one-sided 95% upper confidence bound on $\Delta$ is below zero and reject it if the corresponding lower bound is above zero. Otherwise, we defer the decision and retain the reference receiver.

*Shift recursion.* Even if cancellation changes the output spacing, the input $X = aS + V$ retains the spacing $2a$. We assume the sign $S$ is equiprobable and jointly independent of the input disturbance $V$ and the remaining context. Holding this context fixed, let $d_{\text{old}}(x)$ and $d_{\text{new}}(x)$ be the two receivers' decisions in $\{-1,+1\}$ at input $x$. Define $h(x) = (d_{\text{old}}(x) - d_{\text{new}}(x))/2$.

For a fixed disturbance $V = v$, the candidate's error indicator minus the reference indicator is $h(v + a)$ for the positive sign and $-h(v - a)$ for the negative sign. Thus, the sample mean of an integrable score $\psi(X)$ estimates $\Delta$ without bias if, for all $v$,

$$\psi(v + a) + \psi(v - a) = h(v + a) - h(v - a). \quad (7)$$

Set $\psi(x) = 0$ on $[-a, a)$. Elsewhere, let $\sigma = \text{sgn}(x)$ and step toward this interval by $2a$ at a time (Fig. 2(b)),

$$\psi(x) = \sigma[h(x) - h(x - 2a\sigma)] - \psi(x - 2a\sigma). \quad (8)$$

We then use the mean score in place of (6). Direct recursion requires $\lfloor(|x| + a)/(2a)\rfloor$ extra decisions per receiver and bit, shifting the input along the bit's waveform. If both decisions stay constant beyond $K$ steps from the starting interval, the score only alternates in sign there, and at most $K + 1$ extra decisions are needed. For blind-spot receivers, each shift leaves the interference estimate unchanged, so the original outputs suffice. If a receiver has one decision threshold, applying the same recursion to its errors alone, starting from the interval centered on that threshold, gives exactly the indicator in (2).

Ordentlich [31] compared denoisers given a known channel law. Here, known sign probabilities and additive shifts supply structure absent from general risk estimation with a single unlabeled mixture [32].

## IV. EXPERIMENTS

### *A. Setup*

Each frame contains 5,120 independent, equiprobable bits mapped to 2,560 QPSK symbols. We upsample by 16 and apply a root-raised-cosine filter with a roll-off factor of 0.5, yielding 40,960 complex samples. We mix these waveforms with recorded interference from the public RF Challenge dataset [1] (ICASSP 2024 release [33]) at nominal signal-to-interference-plus-noise ratios (SINRs) of −24, −21, −18, and −15 dB. Relative to the QPSK band, EMISignal1 is typically narrower, CommSignal2 and CommSignal3 are much wider, and CommSignal5G1 is about as wide (Fig. 3).

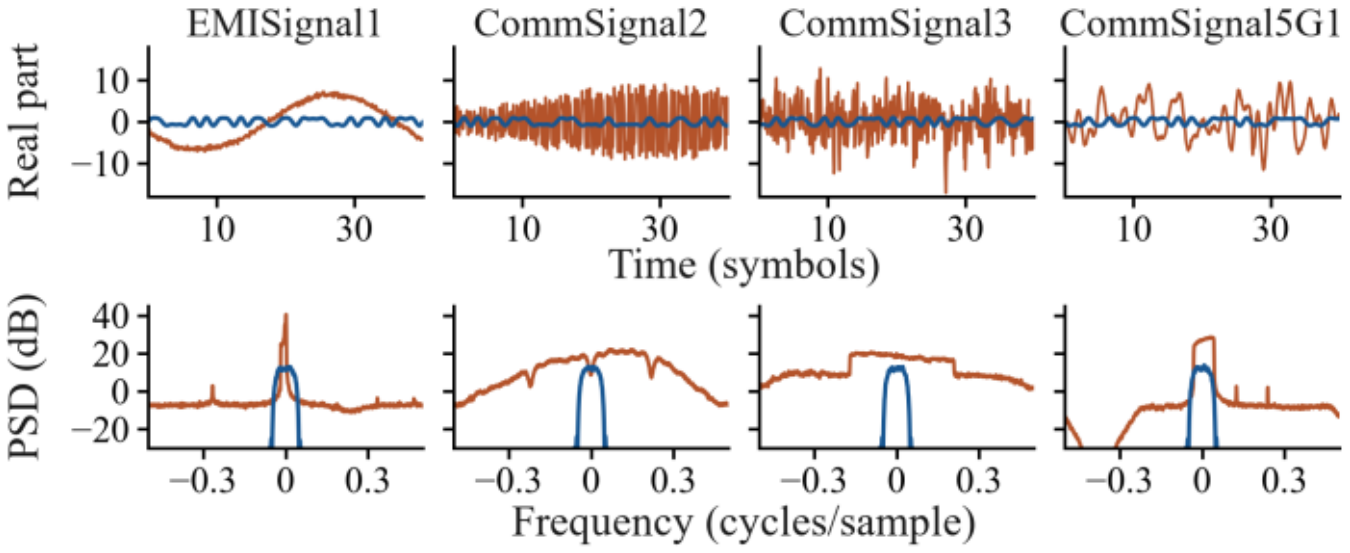

Fig. 3. QPSK signal (blue) and recorded interference (red) in the first development frame of each type at −15 dB SINR. Top: 40-symbol excerpt. Bottom: power spectral density (PSD).

The *source* receiver uses a 30-layer blind-spot network based on WaveNet [34], trained only on EMISignal1 mixtures. The other three interference types were unseen during source training. We fine-tune the source receiver on target-domain mixtures to obtain the *adapted* receiver. Neither stage requires bit labels or isolated interference recordings. We use 128 adaptation frames per target domain, with 4,096 steps fixed for CommSignal2 and CommSignal3 and 9,000 steps selected by held-out counts for CommSignal5G1. The *none* baseline makes hard decisions on least-squares symbol estimates.

Development covers 65 blind-spot and three least-squares configurations on EMISignal1, CommSignal2, and CommSignal3 at four SINRs (272 conditions). Testing adds matched filtering and two whitening receivers using a fixed spectrum or a spectrum estimated from the other half of the frame. Each interference type has 100 held-out frames (512,000 bits) per SINR from 50 recordings (42–46 for EMISignal1).

For CommSignal3 and CommSignal5G1, we saved the alternating-bin estimates and all 16 update decisions before accessing the transmitted bits. We subsequently added eight baselines and two interference types (EMISignal1 and CommSignal2), with all baseline settings fixed in advance using the development set. For these two interference types, we saved all estimates and decisions before accessing the transmitted bits for the present evaluation. These recordings had previously been used to evaluate other receivers.

We selected the number of Gaussian mixture components (1–12) by minimizing the Bayesian information criterion. For XGBoost, we used the hyperparameters reported in [12] and selected the unreported learning rate and the histogram range through cross-validation on the development set. We trained XGBoost on 4,000 labeled EMISignal1 development samples. Both calibration methods also used only EMISignal1 labels.

### *B. BER Estimation*

Across 92 test conditions, alternating-bin counting achieved a maximum absolute error of 0.19 percentage points (Table I). All empirical BERs (1%–45%) fell within the approximate error bars from (5). Conditions with the same interference type shared recordings.

TABLE I
LABEL-FREE METHODS ON HELD-OUT DATA

| | Max. absolute error | | | | Mean | Adopted | |
|---|---|---|---|---|---|---|---|
| Method | EMI | CS2 | CS3 | 5G1 | error | harm. | benef. |
| Our count | **0.16** | **0.19** | **0.18** | **0.13** | **0.07** | **0/7** | **18/18** |
| Gaussian mixture [10] | 0.29 | 0.33 | 0.27 | 0.40 | 0.09 | **0/7** | **18/18** |
| XGBoost† [12] | 0.34 | 2.00 | 0.24 | 0.69 | 0.23 | **0/7** | **18/18** |
| Average confidence [15] | 11.1 | 7.88 | 0.47 | 27.8 | 4.76 | **0/7** | 15/18 |
| Calibrated confidence† [18] | 1.35 | 8.27 | 13.0 | 25.0 | 3.94 | **0/7** | 15/18 |
| Calibrated threshold† [16] | 2.87 | 52.5 | 56.0 | 69.8 | 22.3 | **0/7** | 15/18 |
| Blind EVM [13] | 9.28 | 5.14 | 4.18 | 23.9 | 4.53 | **0/7** | 15/18 |
| VERITAS [7] | – | – | – | – | – | **0/7** | 16/18 |
| Confidence vote [25] | – | – | – | – | – | 7/7 | 2/18 |

Errors are in percentage points over 92 held-out conditions with EMISignal1 (EMI), CommSignal2 (CS2), CommSignal3 (CS3), and CommSignal5G1 (5G1). The last two columns count adopted updates among seven harmful and 18 beneficial ones. †Trained or calibrated on labeled EMISignal1 data, so the other three types are unseen. The mixture adapts the blind expectation-maximization method of [10] to the known spacing. For equiprobable bits, average confidence equals the basic estimator in [16] and the one in [14]. VERITAS and the confidence vote give decisions only. Bold: best.

The mean absolute errors of alternating-bin counting and the Gaussian mixture model were comparable (0.07 and 0.09 percentage points), whereas that of XGBoost was 0.23. For 5,120-bit blocks, however, the Gaussian mixture model had a lower root-mean-square error except on CommSignal2.

In Fig. 4, the estimated-to-empirical BER ratio stayed near unity for alternating-bin counting and the Gaussian mixture model but reached 3.6 for average confidence. On CommSignal5G1, average confidence and blind error vector magnitude (EVM) yielded maximum absolute errors of 27.8 and 23.9 percentage points, respectively (Table I). Alternating-bin counting requires no labeled training data and involves neither model-order selection nor iterative fitting. In 16 timed test conditions, it took about 0.01 s each on one CPU core, versus 0.3–4.2 s for the mixture with order selection.

In a separate check, label-free amplitude estimation [27], [28] succeeded in 12 of the 16 interference–SINR settings, with relative errors of at most 0.7%. It failed at all four SINRs for CommSignal3. Counting with the estimated amplitudes gave a maximum error of 0.19 percentage points over 68 conditions.

### C. Update Decisions

We compared *adapted* with *source* and *source* with *none* at each test SINR (Table II). Of 28 comparisons, 25 met the prespecified scoring threshold, an empirical BER ratio of at least 1.02 or at most 1/1.02. The rule adopted all 18 beneficial candidates and rejected all seven harmful ones. All rejections involved the source model versus no cancellation on CommSignal2 and CommSignal3. The three decisions below the threshold also agreed with the empirical ordering.

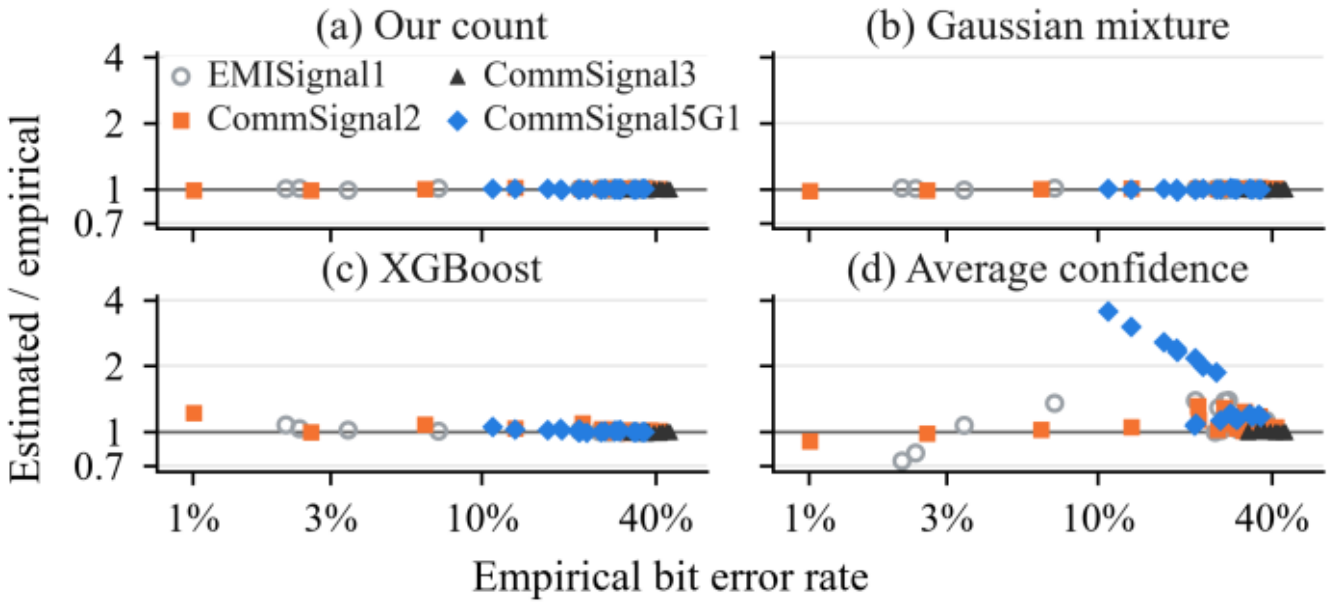

Fig. 4. Estimated-to-empirical BER ratio versus empirical BER for the 92 held-out conditions on logarithmic axes. Unity indicates exact agreement.

TABLE II
TEST BER RATIOS AND LABEL-FREE DECISIONS

| New/old, by SINR (dB) | −24 | −21 | −18 | −15 |
|---|---|---|---|---|
| *EMISignal1* | | | | |
| source/none | 0.186 **A** | 0.090 **A** | 0.066 **A** | 0.062 **A** |
| *CommSignal2* | | | | |
| adapted/source | 0.315 **A** | 0.166 **A** | 0.073 **A** | 0.032 **A** |
| source/none | 1.141 **R** | 1.192 **R** | 1.282 **R** | 1.434 **R** |
| *CommSignal3* | | | | |
| adapted/source | 0.981 A* | 0.970 **A** | 0.953 **A** | 0.926 **A** |
| source/none | 1.020 R* | 1.029 **R** | 1.047 **R** | 1.077 **R** |
| *CommSignal5G1* | | | | |
| adapted/source | 0.841 **A** | 0.792 **A** | 0.761 **A** | 0.747 **A** |
| source/none | 0.988 A* | 0.980 **A** | 0.975 **A** | 0.961 **A** |

Entries give the empirical BER ratio (candidate/reference) and the decision made before scoring (A: adopt, R: reject; bold: scored, all correct). *Ratio between 1/1.02 and 1.02 before rounding, excluded from scoring. The source receiver was trained on EMISignal1, so that type has no adapted receiver.

The Gaussian mixture model and XGBoost matched alternating-bin counting in all 25 scored comparisons (Table I). VERITAS failed to adopt two beneficial updates, whereas the confidence vote adopted all seven harmful updates but only two of the 18 beneficial ones. Across all 28 comparisons, however, alternating-bin counting estimated BER changes more accurately, with a mean absolute error of 0.10 percentage points against 0.21 (Gaussian mixture) and 0.24 (XGBoost).

On the development set (272 conditions, BERs of 0.4%–45%), the maximum absolute error was 0.26 percentage points, and the rule adopted all 150 significantly beneficial updates beyond the scoring threshold and none of the 69 significantly harmful ones. An additional check of sign independence had deferred three of the beneficial updates. We removed it before testing because it failed its prespecified controls. On these 219 updates, shift recursion matched 218 of the decisions but had a larger mean absolute error in $\Delta$ (0.10 versus 0.06 percentage points), so we favor counting when both receivers satisfy (4).

Table III shows four constructed stress tests in which cancellation depended on the current sample. In three, counting predicted a decrease although BER increased. At $A = 7$, it detected the increase but underestimated it. XGBoost incorrectly adopted all four harmful updates, whereas the Gaussian mixture model adopted three. VERITAS adopted all three harmful updates on CommSignal3 and was undefined on CommSignal2. Only shift recursion identified the direction of all four BER changes, with errors below 0.5 percentage points.

TABLE III
BER CHANGES UNDER NONLINEAR CANCELLATION

| New − old (points) | CommSignal2 | CommSignal3 | | |
|---|---|---|---|---|
| | | $A = 3$ | $A = 5$ | $A = 7$ |
| True | +6.91 | +12.12 | +15.73 | +12.48 |
| Our count | −21.95 | −27.83 | −12.97 | +6.49 |
| Shift score $\psi$ | **+7.01** | **+11.63** | **+16.03** | **+12.71** |
| Gaussian mixture | −20.35 | −24.80 | −17.67 | +3.56 |
| XGBoost | −16.30 | −18.66 | −13.57 | −2.11 |
| Average confidence | n/a | −25.26 | −17.91 | −7.54 |
| VERITAS | n/a | A | A | A |
| Confidence vote | R | D | R | R |

Changes are in percentage points; bold: closest to true. These tests reuse development data. CommSignal2 uses continuous cancellation (80 frames, 20 recordings). CommSignal3 uses hard cancellation of amplitude $A$ in units of $a$ (28 frames, 28 recordings); a linear control ($A = 0$, true +1.14) was correctly rejected by all five estimates. Average confidence and VERITAS were undefined (n/a) when the estimated disturbance power was not positive. A, R, and D denote adoption, rejection, and deferral.

## V. CONCLUSION

Alternating-bin counting estimates BER without a model of the disturbance distribution. When a receiver changes the sign spacing at its output, shift recursion uses the input spacing to estimate the BER difference instead. Together, they let an adaptive receiver assess an update from received mixtures alone.

We tested synthetic QPSK with recorded interference and with calibrated gain and phase. Only one held-out BER was below 2%. None of the three adapted receivers performed worse than its source model in testing, so evidence for detecting harmful adaptation comes mainly from development data.

## ACKNOWLEDGMENT

Generative AI tools assisted with figures and language editing, including rewording in Section I. The first author worked through the derivations in Sections II and III with assistance from these tools and thoroughly verified all AI-assisted content.